\documentclass[aps,prl,twocolumn,reprint,superscriptaddress]{revtex4-2}
\usepackage{graphicx}
\usepackage{amsmath}
\usepackage{amssymb}
\usepackage{colordvi}
\usepackage{mathrsfs}
\usepackage{bm}
\usepackage{verbatim}
\usepackage{dcolumn}
\usepackage{epsfig}
\usepackage{subfigure}
\usepackage[colorlinks,allcolors=blue]{hyperref}
\usepackage{ulem}
\usepackage{dsfont}
\usepackage{makecell}

\begin{document}
	\title{Braiding of Majorana Zero Modes in a Three-Level Rabi Resonance System }
	\author{Hongfa Pan}
    \affiliation{International Centre for Quantum Design of Functional Materials and Department of Physics, University of Science and Technology of China, Hefei, Anhui 230026, China}
    \affiliation{Hefei National Laboratory, University of Science and Technology of China, Hefei 230088, China}
	\author{Zhenhua Qiao}
    \email[Correspondence author:~]{qiao@ustc.edu.cn}
   \affiliation{International Centre for Quantum Design of Functional Materials and Department of Physics, University of Science and Technology of China, Hefei, Anhui 230026, China}
   \affiliation{Hefei National Laboratory, University of Science and Technology of China, Hefei 230088, China}
   \affiliation{Department of Physics, Taiyuan Normal University, Jinzhong, Shanxi 030619, China}
   	\author{Qian Niu}
    \affiliation{International Centre for Quantum Design of Functional Materials and Department of Physics, University of Science and Technology of China, Hefei, Anhui 230026, China}
   \date{\today{}}
\begin{abstract}
We propose a Rabi-resonance-based protocol to braid two Majorana zero modes (MZMs) in a three-level system consisting of a degenerate MZM manifold and two
excited states, which can be realized in a three-site Kitaev chain. Gate drives selectively couple the MZMs to
the excited states, enabling their exchange
through two independent pathways with
sequential or parallel pulses. The required relative $\pi$ phase shift between
the pathways is controlled by the initial drive
phases and inter-pulse delays. The same gates and drive tones enable MZM
parity readout and proof-of-principle detection of the braiding phase.
\end{abstract}

\maketitle
\textit{Introduction---.} Topological superconductors (TSCs) can
host Majorana zero modes (MZMs)~\cite{C.Nayak2008,Kitaev2001,Green2000,Sato2017,Y.Oreg2010,R.M.Lutchyn2010,F.Pientka2017,zhang2013,C.L.M.Wong2012,Liu2018,Y. Ando2025,J-FJ2024,HJGao2026}, whose non-Abelian statistics underpin fault-tolerant topological quantum computation~\cite{C.Nayak2008,Sato2017}. Braiding enables the manipulation of Majorana qubits through exchanges of MZMs~\cite{Alicea2011,Qiao2024,X.-J.Liu2014,D.Aasen2016}.
Yet even the elementary exchange of two MZMs,
which imprints a $\pi$ phase on one of them,
remains experimentally elusive in TSCs. The lack of conclusive evidence for topological
superconductivity in many candidate
systems~\cite{S. Das Sarma2023,kayyalha2020,pan2020}
motivates the exploration of highly controllable
artificial platforms.
Moreover, conventional adiabatic braiding
imposes competing constraints on the operation
time. Slow operation increases exposure to
quasiparticle poisoning~\cite{Rainis2012, C. M. Marcus2017,Karzig2021}, whereas excessively
fast operation can induce diabatic
errors~\cite{Knapp2016,Boross2024, Corneliu_Malciu2018}.

Rabi control is well established in conventional
quantum information processing~\cite{E. Prada2020,O. Painter2020,M. Hays2018,Petrazzini2024,G. Katsaros2018,Clarke2008}
and has also been explored in Majorana
systems~\cite{Y. V. Nazarov2021,Pan2025}.
Combining resonant control with nonlocal
Majorana encoding offers a compromise between
topological protection and operational flexibility, relaxing adiabaticity constraints.
Recent experiments have realized two- and three-site Kitaev chains in gate-defined quantum-dot (QD) systems~\cite{S. Goswami2024,S. Goswami2025,vanLoo2026}, which allow precise electrical tuning of
local potentials and inter-dot couplings. Coherent parity
oscillations have also been observed in
coupled minimal Kitaev chains~\cite{Zatelli2026},
supporting the feasibility of manipulating
Majorana parity states. Demonstrating MZM
braiding in these systems is therefore a
crucial next step. In parallel, semiconductor nanowire platforms~\cite{Y.Oreg2010,R.M.Lutchyn2010,Mourik2012,Furdyna2012} have seen significant progress, including parity readout via quantum capacitance~\cite{Aghaee2025,Sau2025}. However, physically exchanging MZMs in a
one-dimensional nanowire or short chain
requires additional spatial routing. Many proposals therefore employ T-shaped networks~\cite{Alicea2011,Corneliu_Malciu2018,Liu2021,Qiao2024}, yet experimental progress along this route remains limited.  
\begin{figure}
 	\centering 
 	\includegraphics[width=0.48\textwidth]{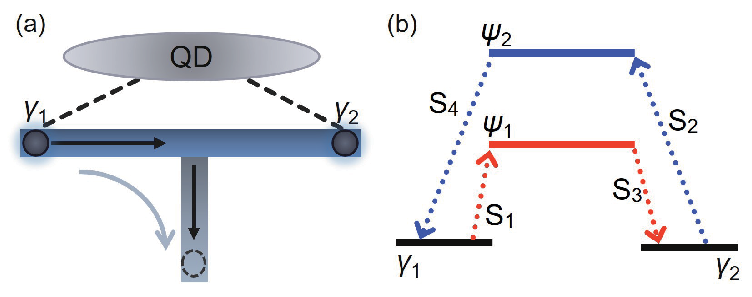}\caption{(a) Schematic of MZM braiding in a T-junction of TSC nanowires, with parity readout via a coupled QD. (b) Resonant exchange of two MZMs in a three-level system. The red and blue arrows represent the two exchange pathways.}
 	\label{fig0}
\end{figure}

In this Letter, we propose a Rabi-resonance-based protocol to effectively exchange two MZMs in a three-level system consisting of a degenerate MZM manifold and two excited states. We show that this architecture can be realized in a three-site Kitaev chain without requiring a T-junction. Periodic gate drives at the chain ends
selectively couple the MZMs to the excited
states, enabling their exchange through two
independent pathways in a compact four-step
pulse sequence. The required relative $\pi$ phase shift
is controlled by the initial drive phases
and inter-pulse delays. This architecture allows flexible pulse sequencing, including fully sequential,
fully parallel, and asynchronous operation. We verify the exchange in the many-body Hilbert space and demonstrate that two consecutive
exchanges implement a Pauli-$Z$ gate.
The same resonant framework enables unified
readout of MZM parity and the braiding phase.
Parity-selective driving maps the MZM parity
onto the occupation of an excited mode. For a proof-of-principle demonstration of
phase readout, we consider an equal-weight
superposition of states with opposite MZM
parities within a fixed total fermion-parity
sector. Following a double
exchange, an analysis pulse converts the relative
phase accumulated under the Pauli-$Z$ operation
into an excited-state occupation probability. Both the MZM parity and the braiding phase can thus be measured via charge sensing.

\textit{Three-level Model---.} A single braiding operation exchanges two
MZMs and introduces a relative $\pi$ phase
shift between them,
corresponding to the transformation
\begin{equation}
	U_{12} \gamma_1 U_{12}^\dagger = \gamma_2, \quad U_{12} \gamma_2 U_{12}^\dagger = -\gamma_1,
	\label{eq1}
\end{equation}
where $U_{12}$ is the operator that exchanges $\gamma_1$ and $\gamma_2$. Physically exchanging two MZMs typically
requires a T-junction of TSC nanowires, with one mode routed along the vertical arm [Fig.~\ref{fig0}(a)]. The parity of the two MZMs can be read out by coupling them to a QD~\cite{Aghaee2025}. In a three-level system hosting two MZMs, the exchange can instead be implemented through two independent pathways $(\mathrm{S}_1,\mathrm{S}_3)$ and $(\mathrm{S}_2,\mathrm{S}_4)$, mediated by two excited states of distinct energies
[Fig.~\ref{fig0}(b)]. This eliminates the
need for a T-junction.

\begin{figure}
	\centering 
	\includegraphics[width=0.49\textwidth]{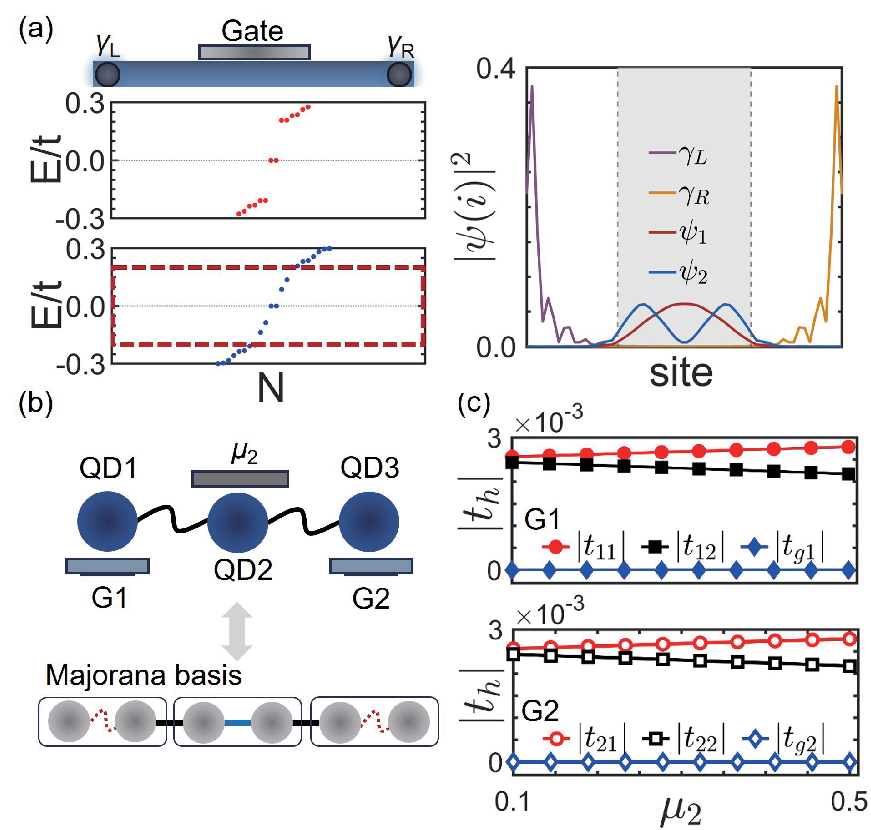}
	\caption{(a) A TSC nanowire with a middle gate.
	The gated spectrum (blue dots) features two
	isolated in-gap Andreev bound states absent
	in the ungated spectrum (red dots). The right panel
	shows their spatial probability densities
	alongside those of the MZMs. Shading indicates
	the gated region.
	(b) Schematic of the three-site Kitaev chain
	and its representation in the Majorana basis.
	The red dotted lines indicate the couplings
	induced by gates G1 and G2. (c) Coupling strengths as functions of $\mu_2$ when G1 (upper panel) or G2 (lower panel) is active. $t_{g1}$ and $t_{g2}$ denote the residual couplings of the non-addressed MZM to the
	excited states. We set $t=\Delta=0.5$, $\mu_1=\mu_3=0$,
	and the active gate amplitude to $0.01t$.}
	\label{fig1}
\end{figure}

Such a three-level system can be realized on several different TSC platforms. One possible realization is a TSC nanowire [see Fig.~\ref{fig1}(a)]: its bulk continuum makes it challenging to isolate a clean three-level system, but local chemical-potential tuning overcomes this difficulty. As shown in
Fig.~\ref{fig1}(a), a middle gate can generate in-gap Andreev bound states, which, together with the two MZMs, form our desired three-level system (blue dots). Without the middle gate, the excited states form a dense bulk spectrum (red dots) [see details in the Supplemental Material~\cite{SM}]. The same strategy applies to other TSC platforms~\cite{Sato2017,F.Pientka2017}, including higher-order TSCs~\cite{Yan2019}, where local engineering of the gapped boundaries can provide auxiliary
subgap states for resonant coupling between
Majorana corner modes. A $\pi$ Josephson junction of TSC nanowires~\cite{Alicea2011,Qiao2024} offers another potential realization, in which the two MZMs and Andreev bound states form a three-level system. Alternatively, in a hybrid QD--TSC system, two discrete QD levels
can serve as auxiliary states, with periodically
modulated tunnel couplings enabling resonant
transitions between the MZMs and the QD levels.

Recently, the three-site Kitaev chain has been experimentally demonstrated~\cite{S. Goswami2025} and coherent parity oscillations of MZMs have been reported in coupled minimal Kitaev chains~\cite{Zatelli2026}. We therefore adopt the well-characterized three-site chain as our concrete platform. Gates G1 and G2 provide time-periodic drives on sites~1 and~3, respectively. The total Hamiltonian $H=H_0+H_g$ consists
of the static and driving terms,
\begin{equation}
	\begin{aligned}
		H_{0} &= -\sum_{i=1}^{3}\mu_{i}c^{\dagger}_{i}c_{i}
		-t\sum_{i=1}^{2}\left(c^{\dagger}_{i}c_{i+1}+\mathrm{H.c.}\right)\\
		&\quad +\Delta\sum_{i=1}^{2}\left(c_{i}^\dagger c_{i+1}^\dagger+\mathrm{H.c.}\right),\\
		H_{g} &= \sum_{i=1}^{2}v_{gi}\cos[\omega_i(\tau-\tau_i^{\mathrm{on}})+\phi_{gi}]c^{\dagger}_{2i-1}c_{2i-1},
	\end{aligned}
\end{equation}
where $c_i^\dagger$ ($c_i$) creates (annihilates) an electron on site $i$; $\mu_i$, $t$, and $\Delta$ are the on-site potential, nearest-neighbor hopping amplitude, and superconducting pairing potential; $v_{gi}$, $\omega_i$, $\phi_{gi}$,
and $\tau_i^{\mathrm{on}}$ denote the amplitude,
frequency, initial phase, and onset time of the drive applied by gate G$i$, respectively. At the sweet spot $\Delta=t\neq0$ with $\mu_i=0$ on all sites, two MZMs ($\gamma_1=i(c_1^\dagger-c_1)$ and $\gamma_2=c_3^\dagger+c_3$) are localized on sites 1 and 3, respectively. A finite $\mu_2$ couples the two Majorana
operators on site~2 [blue line in the lower
panel of Fig.~\ref{fig1}(b)], lifting the
degeneracy of the two excited modes while
preserving the zero energy and end localization
of both MZMs. The resulting excited states
$\psi_{1,2}$ extend over all three sites
and have distinct energies $E_{1,2}$, whose
tunable separation enables frequency-selective
resonant driving.

\textit{Braiding two MZMs---.}
In the Bogoliubov--de Gennes (BdG) basis
$\{|\gamma_k\rangle,|p_k\rangle,|h_k\rangle\}$
($k=1,2$), $|p_k\rangle$ and $|h_k\rangle$
denote the particle and hole partners of the
$k$th excited doublet, respectively. The gate-induced coupling matrix elements are $t_{mn}=\langle\gamma_m|\sum_j v_{gj}
c^\dagger_{2j-1}c_{2j-1}|p_n\rangle$. As shown in Fig.~\ref{fig1}(c), each gate couples the adjacent MZM to both excited states while leaving the opposite MZM
uncoupled. Frequency-selective driving
therefore enables four resonant transitions
[Fig.~\ref{fig0}(b)]: $\mathrm{S}_1$ (G1, $\hbar\omega_1=E_1$): $\gamma_1\leftrightarrow\psi_1$;
$\mathrm{S}_2$ (G2, $\hbar\omega_2=E_2$): $\gamma_2\leftrightarrow\psi_2$;
$\mathrm{S}_3$ (G2, $\hbar\omega_2=E_1$): $\gamma_2\leftrightarrow\psi_1$;
$\mathrm{S}_4$ (G1, $\hbar\omega_1=E_2$): $\gamma_1\leftrightarrow\psi_2$.
\begin{figure}
	\centering 
	\includegraphics[width=0.49\textwidth]{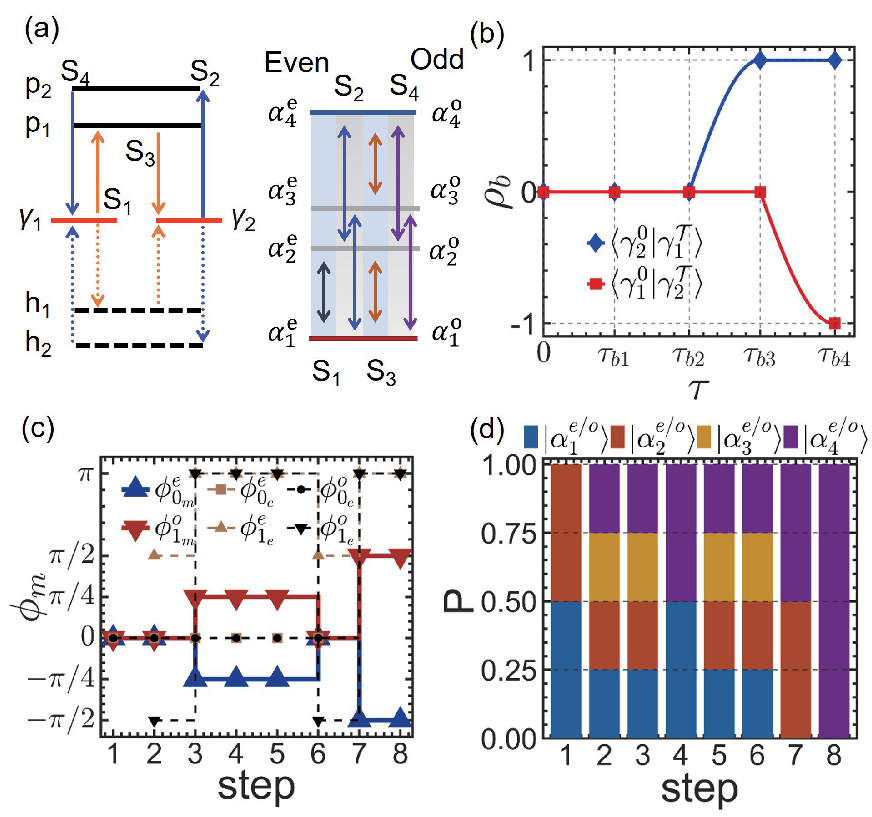}\caption{(a) Schematic of the four-step exchange protocol in the single-particle and many-body pictures. (b) Time evolution of the overlaps
    $\rho_b=\langle\gamma_i^0|\gamma_j^\tau\rangle$
		($i\neq j$) during a single exchange. We set $t=\Delta=0.5$, $\mu_{1,3}=0$ and $\mu_2=0.1$. The control parameters for the four
	sequential steps are
		$[v_{g1}=-0.01t,\,\,v_{g2}=0,\phi_{g1}=-\pi/2]$,
		$[v_{g1}=0,\,v_{g2}=-0.01t,\,\phi_{g2}=\pi+E_{2}\tau_{b1}]$,
		$[v_{g1}=0,\,v_{g2}=-0.01t,\,\phi_{g2}=E_{1}\tau_{b2}]$,
		$[v_{g1}=-0.01t,v_{g2}=0,\phi_{g1}=\pi/2+E_{2}\tau_{b3}]$. Here, $\tau_{bi}$ denotes the end time of
		step $i$. (c) Phase evolution in the even- and odd-parity
		sectors during two consecutive exchanges
		(steps 1--8). Phases are plotted in a common
		gauge and are defined only for components
		with nonzero amplitudes.
		(d) Occupation probabilities of the many-body
		basis states after each step. The populations
		are identical in both parity sectors.}
	\label{fig2}
\end{figure}

Setting $\hbar=1$ and taking the pulse onset
as the time origin, we obtain the effective
interaction-picture Hamiltonian at resonance
($\omega_m=E_n$) under the rotating-wave
approximation (RWA)~\cite{SM,Rabi1937,Bloch1940},
\begin{equation}
	H_{mn}^{I}=\frac{|t_{mn}|}{2}|\gamma_m\rangle
	\big(e^{i\Phi_{mn}}\langle p_n|
	-e^{-i\Phi_{mn}}\langle h_n|\big)
	+\mathrm{H.c.},
\end{equation}
where $\Phi_{mn}=\varphi_{mn}+\phi_{gm}$ combines
the intrinsic coupling phase
$\varphi_{mn}=\arg(t_{mn})$ and the initial drive
phase $\phi_{gm}$.
For an initial state $|\gamma_m\rangle$, the
probability amplitudes in the basis
$\{|\gamma_m\rangle,|p_n\rangle,|h_n\rangle\}$
evolve as
\begin{equation}
	\begin{aligned}
		a(\tau) &= \cos\frac{|t_{mn}|}{\sqrt{2}}\tau, \quad
		b(\tau) = -\frac{i \, e^{-i\Phi_{mn}}}{\sqrt{2}} \sin\frac{|t_{mn}|}{\sqrt{2}}\tau,\\
		c(\tau) &= \frac{i \, e^{i\Phi_{mn}}}{\sqrt{2}} \sin\frac{|t_{mn}|}{\sqrt{2}}\tau.
	\end{aligned}
\end{equation}
A $\pi$ pulse of duration $\tau_\pi=\pi/(\sqrt{2}|t_{mn}|)$ completely transfers the MZM population to an equal-weight
superposition of the particle and hole states,
as required by particle--hole symmetry. The two MZMs are exchanged through two
pathways, each involving two $\pi$ pulses [left panel of Fig.~\ref{fig2}(a)].
Steps $\mathrm{S}_1$ and $\mathrm{S}_3$
transfer $\gamma_1$ to $\gamma_2$ via $\psi_1$,
while steps $\mathrm{S}_2$ and $\mathrm{S}_4$
transfer $\gamma_2$ to $\gamma_1$ via $\psi_2$.

Population exchange alone is insufficient
for braiding. A relative $\pi$ phase shift
between the two exchange pathways is also
required. The phase
mismatch along each pathway consists of two
contributions: the difference in the resonant
coupling phases and the dynamical phase associated
with the inter-pulse delay. Since the MZMs lie at
zero energy, the latter originates solely from
the intermediate excited states. After the two $\pi$ pulses along pathway $i$, the amplitude transferred to the target MZM is~\cite{SM}
\begin{equation}
	\begin{aligned}
		a_i&=-\cos\phi_{\delta_i},\\
		\phi_{\delta_1}&=\Phi_{11}-\Phi_{21}
		+E_1\tau_{\delta_1},\\
		\phi_{\delta_2}&=\Phi_{22}-\Phi_{12}
		+E_2\tau_{\delta_2},
	\end{aligned}
\end{equation}
where $\tau_{\delta_i}$ denotes the time
difference between the onsets of the two
pulses along pathway $i$. The effective phase difference
can be tuned through either the initial drive
phases or the inter-pulse delays. Choosing $\phi_{\delta_1}=\pi$ and
$\phi_{\delta_2}=0$ yields $a_1=+1$ and $a_2=-1$,
corresponding to the Majorana exchange
$\gamma_1\to\gamma_2$ and $\gamma_2\to-\gamma_1$,
in agreement with Eq.~\eqref{eq1}.
This exchange is confirmed by the numerical
simulation in Fig.~\ref{fig2}(b), where the four
pulses $\mathrm{S}_1$--$\mathrm{S}_4$ are applied
sequentially from $\tau=0$ to $\tau_{b4}$.
The evolution of the two MZMs is tracked through
the overlaps $\langle\gamma_i^0|\gamma_j^\tau\rangle$,
where $|\gamma_j^\tau\rangle$ denotes the
time-evolved state of $|\gamma_j^0\rangle$.
For coupling strengths $|t_{mn}|$ on the order
of $\mu$eV, the $\pi$-pulse duration is on the nanosecond timescale.

The use of spectrally distinct excited states suppresses crosstalk between the two exchange
pathways and offers flexibility in pulse sequencing. In the fully sequential scheme,
the four pulses are applied successively,
avoiding interference between simultaneous
drives. In the fully parallel scheme, steps
$\mathrm{S}_1$ and $\mathrm{S}_2$ are performed
simultaneously, followed by simultaneous
execution of $\mathrm{S}_3$ and $\mathrm{S}_4$.
With matched coupling strengths within each
stage, the total operation time is halved. Unequal coupling strengths
and asynchronous pulses are also permitted,
provided that both MZMs complete their transfer
to the excited states before the second stage
begins. Pulse durations and initial phases can
be independently adjusted to achieve the required
$\pi$-pulse areas and compensate for delay-induced
dynamical phases, respectively. This flexibility relaxes the requirements on coupling uniformity and pulse synchronization and may improve robustness against noise and
control errors through pulse optimization.

\textit{Many-body dynamics---.}
We now examine the braiding dynamics in the many-body Hilbert space. Each four-step sequence exchanges the two MZMs and induces a relative phase of $\pi/2$ between the two MZM parity states. Repeating the sequence yields a net
relative phase of $\pi$, implementing a Pauli-$Z$ gate ~\cite{Alicea2011}. Conservation of total fermion parity divides the many-body Hilbert space into independent
even- and odd-parity sectors. In the occupation-number basis $|n_m n_{e_1} n_{e_2}\rangle$,
$n_m$ denotes the occupation of the Dirac mode
formed by the two MZMs, while $n_{e_1}$ and
$n_{e_2}$ denote those of the two excited modes.
The ordered basis states
$\{|\alpha_i^{e/o}\rangle\}_{i=1}^{4}$
are $\{|000\rangle,|110\rangle,|101\rangle,
|011\rangle\}$ for even parity and
$\{|100\rangle,|010\rangle,|001\rangle,
|111\rangle\}$ for odd parity.

 In the interaction picture and under the RWA,
the effective Hamiltonian in each parity
sector reads
\begin{equation}
	H_{me}^{e/o}=\sum_{i<j}\Omega_{ij}^{e/o}\,
	|\alpha_i^{e/o}\rangle\langle\alpha_j^{e/o}|+\mathrm{H.c.},
\end{equation}
where $\Omega_{ij}^{e/o}$ are determined by
the single-particle coupling amplitudes and
drive phases~\cite{SM}. At the single-particle level, a resonant $\pi$ pulse fully transfers the population
between an MZM and an excited doublet.
In the many-body space, the corresponding
coupling strength is
$|\Omega_{ij}|=|t_{mn}|/(2\sqrt{2})$,
so that the same pulse produces a $\pi/2$
rotation in each coupled two-level subspace. Steps~1 and~3 couple the pairs
$\{\alpha_1^{e/o},\alpha_2^{e/o}\}$ and
$\{\alpha_3^{e/o},\alpha_4^{e/o}\}$,
while steps~2 and~4 couple
$\{\alpha_1^{e/o},\alpha_3^{e/o}\}$ and
$\{\alpha_2^{e/o},\alpha_4^{e/o}\}$.
For the parameters of Fig.~\ref{fig2}(b),
each step implements two independent
rotations $R_{x/y}(\pm\pi/2)$, with the
rotation axes and directions determined by
the coupling phases~\cite{SM}.
Starting from the ground state, only one
of the two coupled pairs is populated in
step~1, whereas both participate in steps~2--4 [right panel of Fig.~\ref{fig2}(a)].

To isolate the phase accumulated by the logical states $|0_m\rangle$ and $|1_m\rangle$ encoded in the MZM pair, we project the evolved state onto the $|\alpha_1^{e/o}\rangle$ and $|\alpha_4^{e/o}\rangle$ components. These components can be written as
\begin{equation}
	\begin{aligned}
		|\Psi_{e/o}^{1,4}\rangle&=m_{1/2}\,|0_m/1_m\rangle\otimes|\psi_{e/o}\rangle,\\
		|\psi_{e/o}\rangle&=a_{1/2}|00\rangle_e+b_{1/2}|11\rangle_e,
	\end{aligned}
	\label{eq:target}
\end{equation}
where $|00\rangle_e\equiv|0_{e_1}0_{e_2}\rangle$ and $|11\rangle_e\equiv|1_{e_1}1_{e_2}\rangle$ denote the vacuum and doubly occupied states of the two excited modes, and the subscript $1/2$ refers to the $|0_m\rangle$ (even) and $|1_m\rangle$ (odd) components, respectively. We adopt a common phase convention for the
auxiliary states in both parity sectors. The relevant phases are the arguments of these amplitudes: $\phi_{0_m}^e=\arg m_1$ and $\phi_{1_m}^o=\arg m_2$ in the MZM sector, and $\phi_{0_e}^{e/o}=\arg a_{1/2}$, $\phi_{1_e}^{e/o}=\arg b_{1/2}$ in the excited-mode sector. For initial states $|\alpha_1^e\rangle$ and
$|\alpha_1^o\rangle$, the phases and populations
after each step are shown in
Figs.~\ref{fig2}(c) and~\ref{fig2}(d),
respectively. After step~4, the state is an equal-weight superposition of $|\alpha_1^{e/o}\rangle$ and $|\alpha_4^{e/o}\rangle$, with the MZM phases having acquired the values $\phi_{0_m}^e=-\pi/4$ and $\phi_{1_m}^o=+\pi/4$. Since $|\psi_e\rangle=|\psi_o\rangle$
($a_1=a_2$, $b_1=b_2$), the excited-mode factor is common to $|0_m\rangle$ and $|1_m\rangle$ and drops out of their relative phase. Repeating the four-step sequence (steps~5--8)
completes the second exchange. Up to a common
phase, the two MZM parity states acquire phases
of $-\pi/2$ and $+\pi/2$, respectively.
The resulting relative phase of $\pi$ implements
a Pauli-$Z$ gate. After each exchange, the auxiliary modes
occupy the same state in both parity sectors
and are therefore disentangled from the
Majorana sector. With the drives switched off,
decoherence confined to the auxiliary modes
leaves the reduced Majorana state unchanged. If desired, both auxiliary modes can be coherently
depopulated after the second exchange by two
successive G2-controlled $X_\pi$ pulses without
altering the accumulated relative phase~\cite{SM}.
\begin{figure}
	\centering 
	\includegraphics[width=0.49\textwidth]{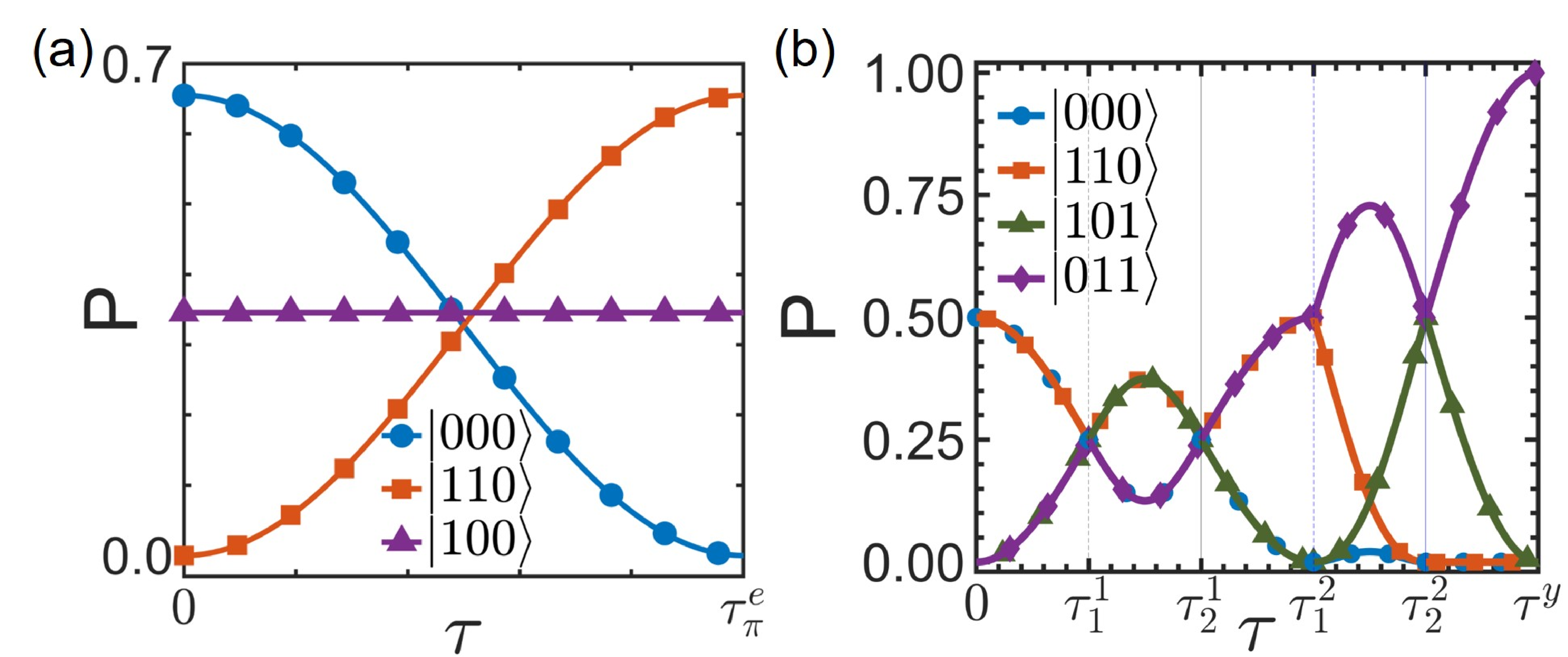}\caption{
		(a) Parity-selective resonance. We set
		$t_{11}e^{i\phi_{g1}}=0.005i$ and
		$t_{21}e^{i\phi_{g2}}=-0.005$.
		The initial state is
		$|\psi_{g1}\rangle=\cos(\pi/5)|000\rangle
		+\sin(\pi/5)|100\rangle$.
		(b) Two successive Majorana exchanges using the
		parallel protocol and readout of the braiding phase.
		From $0$ to $\tau_1^1$, we set
		$t_{11}e^{i\phi_{g1}}=t_{22}e^{i\phi_{g2}}=0.001$.
		From $\tau_1^1$ to $\tau_2^1$, we set
		$t_{12}e^{i\phi_{g1}}e^{-iE_2\tau_1^1}
		=-t_{21}e^{i\phi_{g2}}e^{-iE_1\tau_1^1}=0.001$.
		Each parallel stage implements two
		simultaneous $\pi/2$ rotations.
		The same sequence of effective rotations is
		repeated from $\tau_2^1$ to $\tau_2^2$.
		Finally, from $\tau_2^2$ to $\tau^y$, only G2
		is activated with
		$t_{21}e^{i\phi_{g2}}e^{-iE_1\tau_2^2}=0.001$
		to implement a $Y_{-\pi/2}$ analysis pulse.}
	\label{fig3}
\end{figure}

\textit{Parity and phase readout---.} We exploit resonant Rabi oscillations to read out the MZM parity and demonstrate
proof-of-principle detection of the braiding phase using the same gates and drive tones. Driving both gates simultaneously at
$\omega_1=\omega_2=E_1$ resonantly couples
both MZMs to the first excited state.
For an initial state in the ground-state
manifold, the effective Hamiltonian
under the RWA reads
\begin{equation}
	H_{\mathrm{me}}^{\mathrm{p}}
	=\sum_{a=1}^{2}\frac{1}{2\sqrt2}
	\bigl(it_{21}e^{i\phi_{g2}}+(-1)^{a}t_{11}e^{i\phi_{g1}}\bigr)
	|\alpha_1^{a}\rangle\langle\alpha_2^{a}|+\mathrm{H.c.},
	\label{eq:H_readout}
\end{equation}
where $a=1,2$ labels the even- and odd-parity sectors, respectively. Parity selectivity is achieved by tuning the relative phase and amplitude of the two drives. Setting $it_{21}e^{i\phi_{g2}}=-t_{11}e^{i\phi_{g1}}$ doubles the coupling in the even sector while cancelling it in the odd sector, which remains dark. A resonant $Y_\pi$ pulse then transfers $|000\rangle$ to $|110\rangle$ while
leaving $|100\rangle$ unchanged
[Fig.~\ref{fig3}(a)]. Parity is thus mapped onto the occupation of the first excited mode, which is populated
for even parity and empty for odd parity.
This occupation difference can be detected
by charge sensing. Reversing the sign of the $t_{11}$ term,
$it_{21}e^{i\phi_{g2}}=+t_{11}e^{i\phi_{g1}}$, selectively drives the odd-parity sector while
leaving the even-parity sector dark, so that $|100\rangle$ is mapped to $|010\rangle$ with $|000\rangle$ left unperturbed; odd-parity-selective readout then follows with the same detector. 

The same sequence also enables initialization. For convenience, we represent the initial parity populations by
$|\psi_{g1}\rangle=a|000\rangle+b|100\rangle$.
Since both the dynamics and readout conserve
total fermion parity, the readout signal depends
only on $|a|^2$ and $|b|^2$.
An even-parity-selective $Y_\pi$ pulse transfers
the $|000\rangle$ component to $|110\rangle$
while leaving the $|100\rangle$ component
unchanged, yielding $a|110\rangle+b|100\rangle$.
Assuming an ideal projective measurement
of the first excited-mode occupation,
the system collapses to either
$|110\rangle$ or $|100\rangle$.
For the former outcome, a second $Y_\pi$ pulse
returns the system to the vacuum $|000\rangle$.
For the latter, the system is already initialized
in $|100\rangle$.

As a proof-of-principle demonstration of phase readout, we choose the initial state $|\psi_{g2}\rangle=\frac{1}{\sqrt2}\bigl(|000\rangle+|110\rangle\bigr)$, whose two components have opposite MZM
occupations ($n_m=0$ and $n_m=1$)
but the same total fermion parity. Two successive exchanges using the
parallel protocol [Fig.~\ref{fig3}(b)]
induce a relative phase of $\pi$,
consistent with the Pauli-$Z$ operation
on the MZM sector, yielding
$|\psi_{g2}'\rangle=(|101\rangle
-|011\rangle)/\sqrt{2}$
in the interaction picture, up to a
global phase. A subsequent $Y_{-\pi/2}$ analysis pulse,
with its initial phase chosen to compensate
for the relative dynamical phase of the
auxiliary modes, maps the state to
$|011\rangle$~\cite{SM}. The resulting occupation probability is $P^\pi(1_{e_1})=1$, whereas a zero relative
phase yields $P^0(1_{e_1})=0$. The accumulated $\pi$ phase is thus mapped onto the occupation of the first excited mode, enabling its detection through charge sensing. Since the readout uses the same gates and tones as the braiding itself, parity and phase readout are both performed in situ.

\textit{Conclusion---.}
We have proposed a resonant braiding protocol
that exchanges two MZMs through two independent
pathways mediated by spectrally distinct
excited states. The same gates and drive tones
enable in situ MZM parity readout and
proof-of-principle detection of the braiding
phase, providing a unified framework for
Majorana braiding and readout.
The protocol is applicable to a broad class
of platforms supporting spectrally resolved
auxiliary states and independently controllable
resonant couplings to the MZMs. The recent observation of coherent parity
oscillations in coupled minimal Kitaev
chains~\cite{Zatelli2026} supports the
experimental relevance of this approach.
By combining nonlocal Majorana encoding with
coherent resonant control, the protocol relaxes
adiabaticity constraints and allows flexible
pulse sequencing. The exchange fidelity depends on the accuracy of pulse areas and relative phases, with
potential improvements through pulse optimization. Networking such three-level units can offer a
route toward braiding multiple MZMs.
	
\textit{Acknowledgements---.} We acknowledge the financial support from Innovation Program for Quantum Science and Technology (2021ZD0302800), and National Natural Science Foundation of China (Grants No. 12488101, 12474158, and 12234017). We also thank the Supercomputing Center of University of Science and Technology of China for providing the high-performance computing resources.

\end{document}